\documentclass[12pt, draftclsnofoot, onecolumn]{IEEEtran}\usepackage{amsmath,amssymb,amsfonts}
\usepackage{graphicx}
\usepackage{bm}
\usepackage{cite}
\usepackage{xcolor}

\newcommand{\dif}{\mathop{}\!\mathrm{d}}

\newtheorem{theorem}{Theorem}
\newtheorem{corollary}{Corollary}
\newtheorem{remark}{Remark}
\newtheorem{lemma}{Lemma}
\begin{document}

\title{Performance Analysis of a UAV Swarm Around a Quadrilateral No-Fly Zone}

\author{Harilaos G. Sandalidis, Alexander Vavoulas, Nicholas Vaiopoulos, and Konstantinos K. Delibasis

\thanks{The authors are with the Department of Computer Science and Biomedical Informatics, University of Thessaly, Papasiopoulou 2-4, 35\,131, Lamia, Greece. e-mails: \{sandalidis,vavoulas,nvaio,kdelimpasis\}@dib.uth.gr.}%
}

\maketitle

\begin{abstract}
This paper presents a stochastic framework for analyzing an unmanned aerial vehicle (UAV) swarm deployed along an elliptical contour surrounding a convex quadrilateral no-fly zone (NFZ). The UAVs are independently deployed along the contour, following a uniform arc-length distribution, with random altitudes and Gaussian positional perturbations considered to represent practical station-keeping errors. With the receiver (Rx) located at the ellipse center, we derive the UAV-to-Rx distance distributions and obtain semi-closed-form signal-to-interference coverage expressions under Nakagami-$\mathrm{m}$ fading for both uniform-transmitter (Tx) and closest-Tx selection schemes. We also evaluate the swarm-level NFZ violation probability. A case study demonstrates that a suitable geometric safety margin can reduce NFZ violations, while closest-Tx selection improves coverage at the cost of increased interference as the swarm size grows.
\end{abstract}


\section{Introduction}
\subsection{Preliminaries}
\IEEEPARstart{U}{nmanned} aerial vehicles (UAVs) serving as aerial base stations have attracted growing interest for their ability to provide flexible wireless coverage, owing to their rapid deployment and favorable air-to-ground propagation characteristics~\cite{Mozaffari2019,Geraci2022}. In practical deployments, however, their operation must account for no-fly zones (NFZs) established around critical infrastructure and other sensitive areas. Several studies have examined different aspects of NFZ-constrained UAV networks, including joint trajectory and power optimization~\cite{Gao2019NFZ}, robust trajectory and beamforming~\cite{Xu2020NFZ}, learning-based trajectory and resource allocation~\cite{Lee2024NFZ}, continuous-time NFZ avoidance~\cite{Heo2024NFZ}, and joint trajectory and user-assignment optimization~\cite{Wu2024NFZ}. Despite these efforts, the evaluation of communication coverage and NFZ violation probability in finite UAV swarms deployed around protected regions remains relatively unexplored.

Analytical studies of aerial networks often consider circular or rectangular service regions to simplify the analysis. In practice, however, protected areas may have irregular convex shapes, which can be represented by quadrilaterals. To accommodate such geometries, we consider an enclosing ellipse defined as the minimum-area ellipse passing through the four vertices of the quadrilateral. This geometry also facilitates the derivation of UAV-to-Rx distance distributions while accounting for the shape of the protected region~\cite{Vavoulas2026}. In addition, tilted directional antennas can produce non-circular coverage footprints that may be approximated by ellipses under suitable propagation conditions~\cite{Azari2019,You2020}. Related work has also examined distance statistics for randomly distributed terminals within elliptical coverage regions~\cite{Vavoulas2026TVT}.

\subsection{Related Work}
The performance of aerial networks has been extensively studied using stochastic geometry, with existing approaches addressing both large-scale networks modeled through spatial point processes and finite UAV swarms deployed over bounded regions. The related literature can be broadly divided into the following categories.

\emph{Infinite aerial deployments:} A substantial body of research has modeled UAV deployments using Poisson point processes (PPPs) extending over an unbounded spatial domain, typically assuming a fixed UAV altitude. In \cite{Zhou2018Urban}, Zhou \emph{et al.} derived downlink coverage expressions for a planar PPP under Rayleigh fading, whereas Alzenad and Yanikomeroglu \cite{Alzenad2019} investigated heterogeneous aerial-terrestrial networks under Nakagami-$\mathrm{m}$ fading, accounting for both line-of-sight (LoS) and non-line-of-sight (NLoS) propagation. Further studies have extended these models by incorporating additional propagation and antenna characteristics. In particular, Azari \emph{et al.} \cite{Azari2017} considered directional UAV antennas and altitude-dependent shadowing, while Galkin \emph{et al.} in \cite{Galkin2017} incorporated realistic urban blockage effects and antenna beamwidth. From a complementary perspective, Cui \emph{et al.} in \cite{Cui2021} investigated cellular-connected UAV communications using 3GPP antenna and channel models, focusing on aerial users served by terrestrial base stations.

\emph{Finite aerial networks:} Finite UAV networks are commonly modeled using binomial point processes (BPPs) over bounded spatial regions. In this context, Chetlur and Dhillon~\cite{Chetlur2017} developed a fundamental analytical framework to evaluate downlink coverage in finite three-dimensional (3-D) UAV networks, considering a reference Rx served by its nearest UAV under Nakagami-$\mathrm{m}$ fading. Their analysis relies on derivatives of the Laplace transform of the aggregate interference. Sharma and Kim~\cite{Sharma2019} extended the coverage analysis to random 3-D mobile networks, considering UAV mobility within a spatial region rather than positional perturbations around a predefined deployment contour.

\emph{Exclusion zones and NFZs:} Various aspects of NFZ-constrained UAV operations have been investigated in the literature, including trajectory optimization, robust beamforming, learning-based resource allocation, and continuous-time NFZ avoidance~\cite{Gao2019NFZ,Xu2020NFZ,Lee2024NFZ,Heo2024NFZ,Wu2024NFZ}. 
From a stochastic-geometry perspective, Guo \emph{et al.}~\cite{Guo2022} examined UAV-assisted mmWave networks using a Poisson hole process to model spatial exclusion between aerial platforms and ground base stations. They also derived the corresponding nearest-distance distributions under a strongest-average-power association policy. 
Similarly, Matracia \emph{et al.}~\cite{Matracia2021} considered inhomogeneous PPPs with an urban exclusion zone to study the coverage benefits of deploying a sparse aerial tier in rural and exurban areas.

\emph{Altitude and spatial uncertainty:} UAV altitude plays an important role in determining aerial network coverage. Previous studies on finite UAV networks have considered both static deployments and three-dimensional UAV mobility~\cite{Chetlur2017,Sharma2019}. In~\cite{Lohan2021}, Lohan \emph{et al.} derived a low-complexity solution for determining the coverage-optimal hovering altitude of a single UAV base station. Similarly, Zhou \emph{et al.}~\cite{Zhou2018Uplink} investigated the uplink performance of an underlay drone cell deployed to serve temporary events, such as stadium gatherings, identifying an altitude-dependent trade-off between terrestrial and aerial coverage. In a different operating regime, Lou \emph{et al.}~\cite{Lou2025} developed a spherical stochastic-geometry framework for analyzing large-scale high-altitude platform station networks equipped with directional beams.

\emph{Beyond communication:} Coverage analysis has also been extended to scenarios involving functionalities beyond conventional wireless communication. For instance, Jiang \emph{et al.}~\cite{Jiang2024} investigated air-ground integrated sensing and communication networks, employing explicit beamforming to jointly support communication coverage and aerial target sensing.

\subsection{Motivation}

Despite these advances, the stochastic performance of finite UAV swarms deployed around protected regions has not yet been adequately examined. In particular, the effects of positioning uncertainty on communication coverage and NFZ violation probability remain insufficiently explored, especially for deployments along prescribed geometric contours.

To address this gap, we consider a finite UAV swarm deployed along an elliptical contour that encloses a convex quadrilateral NFZ and passes through its four vertices, with an Rx located at the center of the ellipse. Unlike conventional two-dimensional (2-D) deployment models, the considered UAVs are nominally distributed along a one-dimensional (1-D) elliptical contour. To capture practical deployment uncertainties, we introduce Gaussian positional perturbations and random UAV altitudes, and derive the resulting UAV-to-Rx distance distributions. These distributions are then used to obtain semi-closed-form expressions for the signal-to-interference ratio (SIR) coverage probability under Nakagami-$\mathrm{m}$ fading, considering both uniform-transmitter (Tx) and closest-Tx selection schemes.

In addition, we investigate the impact of positioning errors on NFZ protection, as random deviations from the nominal deployment contour may result in UAV violations of the protected region. To this end, we derive the individual and swarm-level NFZ violation probabilities and evaluate the effectiveness of an additional geometric safety margin in mitigating such violations.

\subsection{Contribution}
The main contributions of the paper are outlined as follows.
\begin{itemize}
    \item We model a finite UAV swarm deployed along the minimum-area ellipse enclosing a convex quadrilateral NFZ, with the ground Rx located at its center.

    \item We derive the radial-distance probability density function (PDF) induced by uniform arc-length deployment along the elliptical contour (Theorem~\ref{thm:radial}).
    
    \item We derive the UAV-to-Rx distance distributions under Gaussian positional jitter, accounting for the elliptical geometry and random UAV altitudes (Lemma~\ref{lem:onepoint} and Corollary~\ref{cor:onepoint}).
    
    \item We analyze individual and swarm-level NFZ violation probabilities and assess the effect of a geometric safety margin.

    \item We deduce semi-closed-form SIR coverage expressions under Nakagami-$\mathrm{m}$ fading for uniform-Tx and closest-Tx selection (Theorems~\ref{thm:uniform} and~\ref{thm:closest}).

    \item We evaluate the proposed framework for a representative convex quadrilateral NFZ and validate the analytical results through Monte Carlo simulations.
\end{itemize}

\subsection{Structure}

The remainder of the paper is organized as follows. Section~\ref{sec:model} describes the system model, including the elliptical geometry, UAV deployment, positional uncertainty, and channel assumptions. Section~\ref{sec:dist} derives the radial- and link-distance distributions under positional jitter. Section~\ref{sec:nfz} analyzes the individual and swarm-level NFZ violation probabilities. Section~\ref{sec:cov} develops the coverage analysis under Nakagami-$\mathrm{m}$ fading for uniform-Tx and closest-Tx selection. Section~\ref{sec:num} provides numerical results and validates the analytical expressions through Monte Carlo simulations. Finally, Section~\ref{sec:conc} concludes the paper and discusses potential directions for future research.

\textit{Notation:} Scalar variables, including random variables and their realizations, are set in italic type, e.g., $r$, whereas vectors and matrices are set in boldface, e.g., $\bm{U}$ and $\bm{I}_k$. In particular, $\in$ denotes set membership, $\|\cdot\|$ the Euclidean norm, $\Pr(\cdot)$ the probability of an event, $\mathbb{E}[\cdot]$ the expectation operator, and $\mathrm{d}$ the differential and derivative operator (as in $\int\!f(x)\,\mathrm{d}x$ and $\mathrm{d}^n/\mathrm{d}s^n$). $\mathcal{N}(\bm{\mu},\bm{\Sigma})$ denotes the (multivariate) Gaussian distribution with mean $\bm{\mu}$ and covariance $\bm{\Sigma}$, and $\mathcal{U}[c,d]$ the uniform distribution on $[c,d]$. $\mathcal{L}_f(s)$ denotes the Laplace transform of a function $f(x)$, defined as $\mathcal{L}_f(s)=\int_0^\infty e^{-sx}f(x)\,\mathrm{d}x$. $I_\nu(\cdot)$ is the modified Bessel function of the first kind of order $\nu$~\cite[eq.~(10.25.2)]{Olver2010}, $\Gamma(\cdot)$ the Gamma function~\cite[eq.~(5.2.1)]{Olver2010}, and $E(\cdot,\cdot)$ and $E(\cdot)$ the incomplete and complete elliptic integrals of the second kind, respectively~\cite[eqs.~(19.2.7) and (19.2.8)]{Olver2010}. Finally, $(z)_n=\Gamma(z+n)/\Gamma(z)$ refers to the Pochhammer symbol~\cite[eq.~(5.2.5)]{Olver2010}.

\section{System Model}\label{sec:model}
\subsection{Deployment Framework Overview}

We consider a network of $N$ UAVs providing downlink coverage to a ground Rx located at the center of the  deployment ellipse, which encloses a convex NFZ whose horizontal projection is represented by the quadrilateral $Q$. Accordingly, an NFZ violation is declared whenever the horizontal position of a UAV falls within $\mathcal{Q}$, irrespective of its altitude. This 2-D representation does not account for altitude-dependent flight restrictions. Locating the Rx  at the ellipse center provides a common geometric reference while avoiding additional displacement parameters due to the quadrilateral asymmetry.

The deployment follows a hierarchical procedure. First, the NFZ is enclosed by an ellipse passing through its four vertices, which defines the nominal deployment contour. The UAVs are then independently distributed along this contour according to a uniform arc-length distribution, with each UAV assigned a random altitude. Finally, Gaussian positional perturbations are introduced to account for positional errors. By construction, the nominal UAV positions lie outside the NFZ. However, Gaussian positional perturbations may cause some UAVs to enter the prohibited region. No additional constraints are imposed on the perturbed positions, allowing such violations to be captured explicitly.

\subsection{NFZ Geometry and Deployment Contour}

Let $\mathcal{Q}\subset\mathbb{R}^{2}$ denote an arbitrary convex quadrilateral, with vertices $\bm{P}_i=(x_i,y_i)$, $i=1,\ldots,4$, representing the region that UAVs are prohibited from overflying.
As the deployment contour, we consider the minimum-area ellipse that passes through all four vertices and encloses $\mathcal{Q}$  \cite{Vavoulas2026}. 
This ellipse differs from the Löwner ellipse, which is the minimum-area ellipse enclosing $\mathcal{Q}$ but does not generally pass through all four vertices~\cite{Gruber2011}. The adopted geometry provides a convenient representation of the protected region and facilitates the subsequent characterization of the UAV-to-Rx distance distributions~\cite{Vavoulas2026,Horwitz2024}.

The ellipse is constructed through a similarity transformation $\mathbf{T}_s$ that maps $\mathcal{Q}$ onto a normalized quadrilateral. In the transformed coordinate system, the desired ellipse is obtained from a one-parameter family of circumscribing ellipses by determining the admissible root $u^\star$ of the associated cubic equation~\cite[ch.~11.1]{Horwitz2024}. The inverse transformation  $\mathbf{T}_s^{-1}$ is then applied to recover the ellipse in the original coordinate system. In general Cartesian coordinates, the resulting ellipse is expressed as
\begin{equation}\label{eq:ellipse_general}
D_1x^2+D_2xy+D_3y^2+D_4x+D_5y+D_6=0,
\end{equation}
where $\mathcal{D}_1,...,\mathcal{D}_6\in \mathbb{R}$.

The semi-axes $a\geq b$ and the ellipse center are obtained from the quadratic-form coefficients using standard invariant expressions~\cite{Vavoulas2026}. For convenience, we adopt a Cartesian coordinate system centered at the ellipse center, with the $x$- and $y$-axes aligned with the major and minor axes, respectively. Thus, $\bm{C}=(0,0)$, and all horizontal position vectors, including the NFZ vertices and UAV positions, are expressed with respect to this coordinate system. Any rotation relative to an auxiliary global coordinate system is accounted for through the coordinates of the NFZ vertices. Accordingly, the deployment contour is expressed as
\begin{equation}\label{eq:contour}
\partial\mathcal{S}=
\left\{(x,y):
\frac{x^2}{a^2}+\frac{y^2}{b^2}=1,
\right\}.
\end{equation}
while the corresponding eccentricity and perimeter are given by~\cite[ch.~3.5.2.8.1]{Bronshtein2015}, \cite[eq. (3.329a)]{Bronshtein2015}
\begin{equation}\label{eq:eccentricity}
\mathrm{e}=\sqrt{1-\frac{b^2}{a^2}},
\end{equation}
and
\begin{equation}\label{eq:perimeter}
L=4aE(\mathrm{e}).
\end{equation}

\subsection{UAV Deployment and Ground Rx}
\begin{figure}[h]
\centering
\includegraphics[width=0.7\columnwidth]{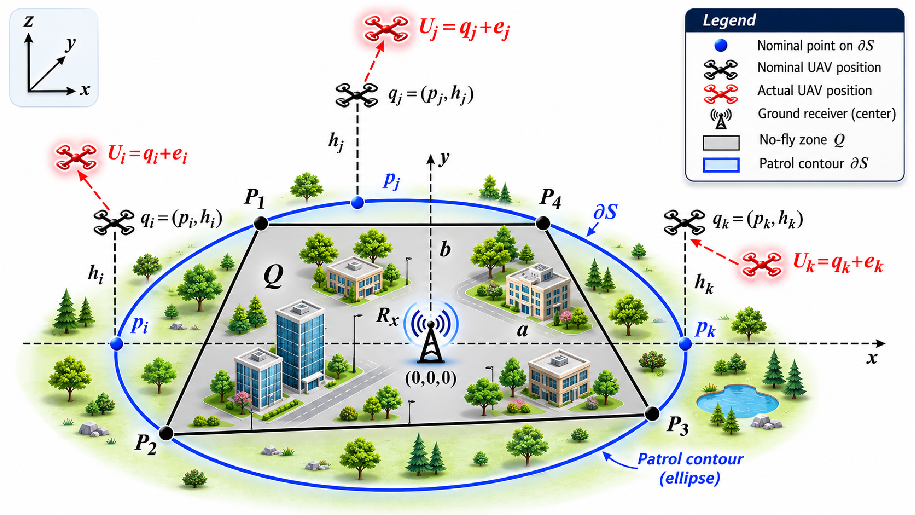}
\caption{System geometry.}
\label{fig:sysgeom}
\end{figure}

Figure~\ref{fig:sysgeom} illustrates the system geometry, including the convex quadrilateral NFZ $\mathcal{Q}$, the adopted deployment ellipse $\mathcal{S}$, the ground Rx at the ellipse center, and the nominal and perturbed 3-D UAV positions.

A single-antenna ground Rx with omnidirectional coverage is located at the center of $\mathcal{S}$. The \(N\) UAVs hover above nominal ground projections \(\{\mathbf p_i\}_{i=1}^{N}\), where the nominal horizontal position of the \(i\)-th UAV is parameterized as
\begin{equation}
\mathbf p_i =
\begin{bmatrix}
a\cos\theta_i\\
b\sin\theta_i
\end{bmatrix},
\qquad i=1,\ldots,N,
\end{equation}
where $\theta_i\in[0,2\pi))$ is the angular parameter specifying the position of the $i^{th}$ UAV along the elliptical contour. The parameters $\theta_i$ are independently sampled so that the corresponding UAV positions are uniformly distributed in arc length along $\partial S$. The adopted deployment model does not impose minimum inter-UAV separation constraints, and collision avoidance is therefore not considered. Each UAV is assumed to employ a directional antenna with its boresight continuously aligned toward the Rx.

Unlike conventional finite-network models that assume UAVs fly at a fixed altitude, we consider i.i.d. random UAV altitudes, uniformly distributed over $[h_1,h_2]$ and independent of their horizontal deployment locations, i.e.,
\begin{equation}\label{eq:altitude}
h_i \sim \mathcal{U}[h_1,h_2], \qquad 0<h_1\leq h_2.
\end{equation}

To model station-keeping errors, the actual position $\bm U_i$ of each UAV is expressed as a perturbation of its nominal position. We consider two positional jitter models:

\begin{itemize}
\item \textit{Horizontal-only jitter} ($k=2$): This model assumes that horizontal positioning errors dominate, while altitude control is sufficiently accurate to keep the UAV at its assigned altitude. Thus,
\begin{equation}
    \bm U_i =
    \begin{bmatrix}
    \bm p_i+\bm{\varepsilon}_i\\
    h_i
    \end{bmatrix},
    \qquad
    \bm{\varepsilon}_i\sim\mathcal N(\bm 0,\sigma^2\bm I_2).
    \label{eq:jitter_pos1}
\end{equation}

\item \textit{Fully isotropic 3-D jitter} ($k=3$): This model accounts for positioning errors in all three spatial dimensions, with equal variance along each coordinate. It is suitable for conditions in which vertical and horizontal deviations are comparable, as may occur under wind disturbances. The actual UAV position is then given by
\begin{equation}
    \bm U_i =
    \begin{bmatrix}
    \bm p_i\\h_i
    \end{bmatrix}
    +\bm{\varepsilon}_i,
    \qquad
    \bm{\varepsilon}_i\sim\mathcal N(\bm 0,\sigma^2\bm I_3).
    \label{eq:jitter_pos2}
\end{equation}
\end{itemize}
In both models, positional perturbations are independent across UAVs. In the 3-D model, Gaussian perturbations are not truncated to enforce nonnegative altitudes, preserving analytical tractability. This assumption should be considered, particularly for large jitter levels.

\subsection{Channel Model and SIR}
We consider full-buffer operation, with all $N$ UAVs transmitting simultaneously over the same frequency channel. The directional transmit antennas are aligned with the ground Rx, and their gains, as well as the omnidirectional Rx antenna gain, are normalized to unity. The effect of positional jitter on antenna alignment is assumed negligible.

Under unit transmit power, the received power from the $i$-th UAV is
\begin{equation}\label{eq:rxpower}
S_i=g_i d_i^{-\alpha},
\end{equation}
where $\alpha>2$ is the path-loss exponent and $d_i=\|\bm{U}_i\|$ denotes the Euclidean distance between the UAV and the Rx. The propagation model does not explicitly account for LoS/NLoS conditions or shadow fading. Instead, small-scale fading is modeled using a Nakagami-$\mathrm{m}$ distribution with an integer shape parameter $m$, resulting in a Gamma-distributed channel power gain $g_i$~\cite{Vavoulas2026TVT}:
\begin{equation}\label{eq:gamma_pdf}
f_{g_i}(x)=\frac{m^m}{\Gamma(m)}x^{m-1}e^{-mx},\qquad x\geq0,
\end{equation}
with $\mathbb{E}[g_i]=1$. The small-scale fading gains are assumed to be i.i.d. and independent of all UAV locations and link distances. Indexing the serving UAV by $0$ and the $N-1$ interfering UAVs by $i=1,\ldots,N-1$, the aggregate interference and the signal-to-interference ratio (SIR) are given by~\cite{Andrews2011}
\begin{equation}\label{eq:sir}
I=\sum_{i=1}^{N-1}g_i d_i^{-\alpha},\qquad \mathrm{SIR}=\frac{g_0 d_0^{-\alpha}}{I}.
\end{equation}
Thermal noise is neglected, as the system is assumed to operate in an interference-limited regime. 

We consider two Tx-selection schemes: \emph{uniform-Tx selection}, where the serving UAV is chosen uniformly at random, and \emph{closest-Tx selection}, where the UAV with the smallest 3-D link distance is selected~\cite{Haenggi2012}. The selection is based on the actual UAV positions, after accounting for positional perturbations. Thus, in the 3-D jitter case ($k=3$), both horizontal and vertical deviations affect the serving UAV selection.

\section{Distance Distributions}\label{sec:dist}
\subsection{Radial Distance Distribution}
The elliptical deployment geometry results in a varying horizontal distance between a UAV on the ellipse boundary and the ground Rx at its center. To characterize this variation, we first derive the distribution of the radial distance from the ellipse center to a randomly selected point on its perimeter.

\begin{figure}[h]
\centering
\includegraphics[width=0.7\columnwidth]{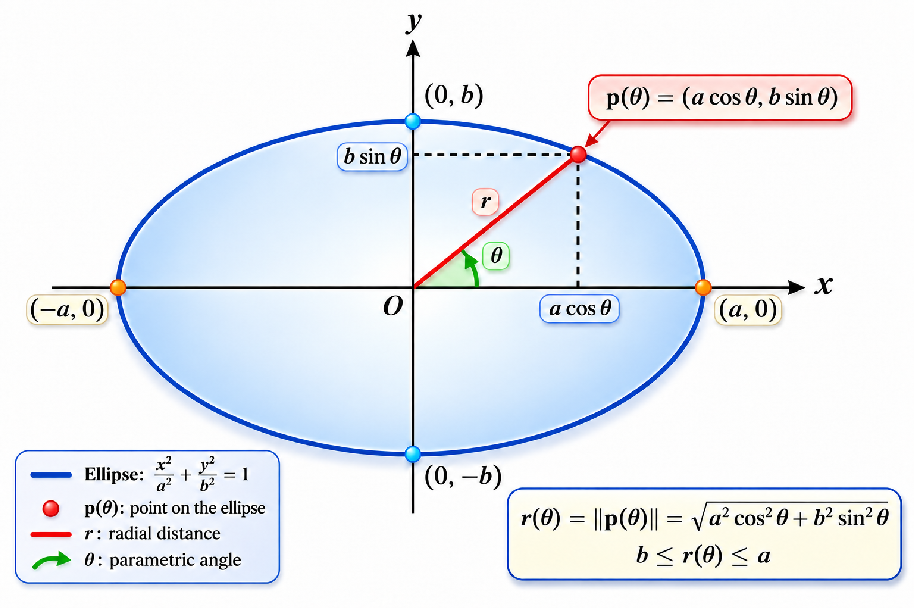}
\caption{Geometry of the elliptical deployment contour.}
\label{fig:geometry}
\end{figure}

As illustrated in Fig.~\ref{fig:geometry}, let $\bm{p}$ denote a point on the elliptical contour and let $r=\|\bm{p}\|$ be its radial distance from the center. For an ellipse with semi-axes $a>b>0$, the radial distance satisfies $b\leq r\leq a$. The following Theorem holds.

\begin{theorem}\label{thm:radial}
Let $\bm{p}$ be sampled uniformly with respect to arc length from the boundary $\partial\mathcal{S}$ of an ellipse with semi-axes $a>b>0$, and let $r=\|\bm{p}\|$. Then $r$ is supported on $[b,a]$, with $f_r(x)=0$ outside this interval, and for $b<x<a$, its PDF and cumulative distribution function (CDF) are given by
\begin{equation}\label{eq:radial_pdf}
f_r(x)=\frac{4x}{L}
\frac{\sqrt{a^2+b^2-x^2}}
{\sqrt{(a^2-x^2)(x^2-b^2)}},
\end{equation}
and
\begin{equation}\label{eq:radial_cdf}
F_r(x)=\frac{E(\phi(x),\mathrm{e})}{E(\mathrm{e})},
\end{equation}
respectively, where $\phi(x)=\arcsin\sqrt{\frac{x^2-b^2}{a^2-b^2}}$.
\end{theorem}
\begin{IEEEproof}
Parameterize the ellipse as
\begin{equation}\label{eq:ellipse_parameterization}
\bm{p}(\theta)=(a\cos(\theta),b\sin(\theta)),\qquad 0\leq \theta<2\pi.
\end{equation}
The arc-length element is $\dif\ell=\sqrt{a^2\sin^2(\theta)+b^2\cos^2 (\theta)}\,\dif \theta$, and hence $L=4aE(\mathrm{e})$. Therefore, uniform sampling with respect to arc length gives 
\begin{equation}
    f_\theta(\theta)=\frac{1}{L}\sqrt{a^2\sin^2(\theta)+b^2\cos^2(\theta)} \qquad \theta\in[0,2\pi).
    \label{eq:arc_length_pdf}
\end{equation} The radial distance is
\begin{equation}\label{eq:radial_distance}
r(\theta)=\|\bm{p}(\theta)\|=\sqrt{a^2\cos^2(\theta)+b^2\sin^2(\theta)},
\end{equation}
so that $b\leq r\leq a$. For any $x \in (b,a)$, the equation $r(\theta)=x$ has four symmetric solutions in $[0,2\pi)$, one in each quadrant. Moreover, $\left|\frac{\dif r}{\dif \theta}\right|=\frac{(a^2-b^2)|\sin(\theta)\cos(\theta)|}{r}$. Hence, by the many-to-one change-of-variables formula,
\begin{equation}\label{eq:radial_change_variables}
f_r(x)=\frac{4}{L}
\frac{\sqrt{a^2\sin^2(\theta)+b^2\cos^2(\theta)}}
{|\dif r/\dif\theta|},
\end{equation}
where $\theta$ is any of the four solutions satisfying $r(\theta)=x$.
From~\eqref{eq:radial_distance}, $\cos^2(\theta)=\frac{x^2-b^2}{a^2-b^2}$ and $\sin^2(\theta)=\frac{a^2-x^2}{a^2-b^2}$. Consequently, $a^2\sin^2(\theta)+b^2\cos^2(\theta)=a^2+b^2-x^2$, and $\left|\frac{\dif r}{\dif \theta}\right|=\frac{\sqrt{(a^2-x^2)(x^2-b^2)}}{x}$. Substituting the above into \eqref{eq:radial_change_variables} gives~\eqref{eq:radial_pdf}.

To obtain the CDF, note that the event $r\leq x$ corresponds, in each quadrant, to an angular interval adjacent to the minor-axis intersection. By symmetry and the arc-length parameterization, its cumulative probability is $F_r(x)=\frac{4a}{L}\int_0^{\phi(x)}
\sqrt{1-\mathrm{e}^2\sin^2(t)}\,\mathrm{d}t$.
Since $L=4aE(\mathrm{e})$, this expression reduces to~\eqref{eq:radial_cdf}, completing the proof.
\end{IEEEproof}

\begin{remark}
For $a>b>0$, the PDF has integrable singularities at $x=b$ and $x=a$, where $\dif r/\dif\theta=0$. For $a=b$, the ellipse reduces to a circle of radius $a$, and the radial distance is deterministic.
\end{remark}

\subsection{Link Distance Distribution under Gaussian Jitter}
We next derive the link-distance distribution under the positional jitter defined in~\eqref{eq:jitter_pos1} and~\eqref{eq:jitter_pos2}. Since the ground Rx is fixed, the link distance is determined by the jittered UAV position relative to a fixed reference point. The following lemma characterizes this distribution.

\begin{lemma}\label{lem:onepoint}
Let $\bm{u}_1,\bm{u}_2\in\mathbb{R}^k$, with
$\delta=\|\bm{u}_1-\bm{u}_2\|>0$, and let
$\bm{U}_1\sim\mathcal{N}(\bm{u}_1,\sigma^2\bm{I}_k)$,
where $\bm{u}_2$ is deterministic. Define
$d=\|\bm{U}_1-\bm{u}_2\|$. Then, for $x\geq0$,
\begin{equation}\label{eq:jitter_det}
f_{d|\delta}^{(k)}(x|\delta)
=
\frac{\delta^{1-k/2}x^{k/2}}{\sigma^2}
e^{-\frac{x^2+\delta^2}{2\sigma^2}}
I_{k/2-1}\!\left(\frac{\delta x}{\sigma^2}\right).
\end{equation}
Equivalently, $d/\sigma$ follows a noncentral chi distribution
with $k$ degrees of freedom and noncentrality parameter
$\lambda=\delta/\sigma$.
\end{lemma}

\begin{IEEEproof}
Let $\bm{\Delta}=\bm{U}_1-\bm{u}_2$. Then
$\bm{\Delta}\sim\mathcal{N}(\bm{u}_1-\bm{u}_2,\sigma^2\bm{I}_k)$.
Thus, $\bm{W}=\bm{\Delta}/\sigma$ follows a
multivariate normal distribution with identity covariance
matrix and mean norm $\lambda=\delta/\sigma$. Consequently,
$\|\bm{W}\|^2$ follows a noncentral chi-squared distribution
with $k$ degrees of freedom and noncentrality parameter
$\lambda^2$. Hence, $\|\bm{W}\|$ follows a noncentral chi
distribution, and scaling by $\sigma$ gives
\eqref{eq:jitter_det}.
\end{IEEEproof}

\begin{corollary}\label{cor:onepoint}
Closed-form expressions for $x\geq0$ and $k=2,3$ follow from Lemma~\ref{lem:onepoint} as 
\begin{align}
k=2:\; & f_{d|\delta}^{(2)}(x|\delta)=\frac{x}{\sigma^2}e^{-\frac{x^2+\delta^2}{2\sigma^2}}I_0\!\left(\frac{\delta x}{\sigma^2}\right),
\label{eq:cor_k2}\\
k=3:\; & f_{d|\delta}^{(3)}(x|\delta)=\frac{x}{\sqrt{2\pi}\sigma\delta}\left[e^{-\frac{(x-\delta)^2}{2\sigma^2}}-e^{-\frac{(x+\delta)^2}{2\sigma^2}}\right].
\label{eq:cor_k3}
\end{align}
\end{corollary}

\begin{IEEEproof}
For $k=3$, substituting
$I_{1/2}(z)=\sqrt{2/(\pi z)}\sinh(z)$
into~\eqref{eq:jitter_det} and using
$\sinh(z)=\frac{1}{2}(e^z-e^{-z})$
readily yields~\eqref{eq:cor_k3}
\cite[eqs.~(10.39.1), (4.28.1)]{Olver2010}.
For $k=2$, the result follows directly from
\eqref{eq:jitter_det}, since $k/2-1=0$.
\end{IEEEproof}

\subsection{Application to the Considered UAV Model}

We apply Lemma~\ref{lem:onepoint} to the two jitter models
introduced in Section~\ref{sec:model}. Since the ground Rx is
fixed at the origin, we set $\bm{U}_1=\bm{U}_i$ and
$\bm{u}_2=\bm{0}$, so that $d=\|\bm{U}_i\|$. Given the nominal
radial distance $r$ and altitude $h$, the nominal link distance is
\begin{equation}\label{eq:nominal_dist}
\delta(r,h)=\sqrt{r^2+h^2}.
\end{equation}

For fully isotropic 3-D jitter ($k=3$), we have
$\bm{U}_i\sim\mathcal{N}(\bm{q},\sigma^2\bm{I}_3)$, where
$\|\bm{q}\|=\delta$. Applying Lemma~\ref{lem:onepoint} yields
\begin{equation}\label{eq:cond_k3}
f_{d|r,h}^{(3)}(x|r,h)
=
\frac{x}{\sqrt{2\pi}\sigma\delta}
\left[
e^{-\frac{(x-\delta)^2}{2\sigma^2}}
-
e^{-\frac{(x+\delta)^2}{2\sigma^2}}
\right].
\end{equation}

For horizontal-only jitter ($k=2$), the altitude remains
unchanged, while the horizontal distance
$\rho=\|\bm{p}+\bm{\varepsilon}\|$ follows a Rice distribution
with parameter $r$. Using $d=\sqrt{\rho^2+h^2}$, we obtain
\begin{equation}\label{eq:cond_k2}
f_{d|r,h}^{(2)}(x|r,h)
=
\frac{x}{\sigma^2}
e^{-\frac{x^2-h^2+r^2}{2\sigma^2}}
I_0\left(
\frac{r\sqrt{x^2-h^2}}{\sigma^2}
\right),
\qquad x\geq h,
\end{equation}
and $f_{d|r,h}^{(2)}(x|r,h)=0$ for $x<h$.

Averaging over the independent radial distance and altitude
distributions gives the unconditional link-distance PDF:
\begin{equation}\label{eq:mixture}
f_d^{(k)}(x)
=
\frac{1}{h_2-h_1}
\int_{h_1}^{h_2}
\int_b^a
f_{d|r,h}^{(k)}(x|r,h)
f_r(r)\,\dif r\,\dif h .
\end{equation}
For fixed-altitude deployments ($h_1=h_2=h_0$), the
altitude averaging is omitted, and $h=h_0$ is used in the
conditional PDF. The resulting distributions are used in
the subsequent coverage analysis.

\section{NFZ Violation Probability}
\label{sec:nfz}

Although UAVs are nominally deployed along the elliptical contour, positioning errors due to wind and other external disturbances may cause them to enter the ground-projected NFZ. Following the 2-D NFZ model described in Section~\ref{sec:model}, a violation is declared whenever a UAV's horizontal projection falls inside $\mathcal{Q}$, regardless of its altitude. The violation probability is then obtained by integrating the horizontal Gaussian error density over $\mathcal{Q}$.

All coordinates are expressed in the reference frame defined in Section~\ref{sec:model}, whose origin is at the ellipse center and whose axes are aligned with the ellipse's principal axes. The conditional probability that a UAV nominally located at $\bm{p}(\theta)$ enters the NFZ due to positioning errors is given by
\begin{equation}
\begin{aligned}
    P_{\mathrm{V}}(\theta)
    = \frac{1}{2\pi\sigma^2}
    \iint_{\mathcal{Q}}
    \exp\left(
    -\frac{\|\bm{v}-\bm{p}(\theta)\|^2}
    {2\sigma^2}
    \right)
    \,d\bm{v},
\end{aligned}
\label{eq:conditional_violation}
\end{equation}
where $\bm{v}=[x,y]^T$ denotes an integration point
within the NFZ.

Averaging over the uniform arc-length deployment gives
the individual-UAV violation probability
\begin{equation}
    \overline{P}_{\mathrm{V}}(\sigma)
    =
    \int_0^{2\pi}
    P_{\mathrm{V}}(\theta)f_\theta(\theta)\,d\theta.
    \label{eq:average_violation}
\end{equation}
The coordinate transformation preserves Euclidean distances and areas and leaves the isotropic Gaussian error distribution unchanged. Substituting~\eqref{eq:arc_length_pdf} into~\eqref{eq:average_violation} yields
\begin{equation}
\begin{aligned}
    \overline{P}_{\mathrm{V}}(\sigma)
    = \frac{1}{L}
    \int_0^{2\pi}
    &P_{\mathrm{V}}(\theta)
    \sqrt{a^2\sin^2(\theta)+b^2\cos^2(\theta)}
    \,d\theta.
\end{aligned}
\label{eq:final_single_probability}
\end{equation}

For a swarm of $N$ UAVs with independent nominal positions
and positioning errors, the probability that at least one
UAV enters the NFZ is
\begin{equation}
    P_{\mathrm{V,swarm}}(\sigma,N)
    =
    1-\left(1-\overline{P}_{\mathrm{V}}(\sigma)\right)^N.
    \label{eq:swarm_violation}
\end{equation}

\section{Coverage Probability}\label{sec:cov}

\subsection{Coverage Probability Formulation}
We now derive the SIR coverage probability for the two considered Tx-selection schemes. The analysis builds on the link-distance distribution obtained in Section~\ref{sec:dist} and employs the Laplace transform of the aggregate interference.

Unless otherwise stated, $f_d^{(k)}(x)$ denotes the
unconditional link-distance PDF obtained from
\eqref{eq:mixture}. The coverage probability is defined as
the complementary CDF (CCDF) of the SIR at threshold
$\beta$~\cite{Haenggi2012}:
\begin{equation}\label{eq:pc_def}
P_c(\beta)=\Pr(\mathrm{SIR}>\beta).
\end{equation}

For the integer Nakagami parameter $m$, conditioning on the
serving distance $d_0$ and using the Gamma distribution
of the desired channel gain yields the standard
Laplace-transform expression~\cite{Sharma2019}
\begin{equation}\label{eq:pc_cond}
P_c(\beta|d_0)
=
\sum_{n=0}^{m-1}
\frac{(-s)^n}{n!}
\frac{\dif^n}{\dif s^n}\mathcal{L}_I(s),
\qquad
s=m\beta d_0^\alpha.
\end{equation}

\subsection{Uniform-Tx Selection}

\begin{theorem}\label{thm:uniform}
Under uniform-Tx selection, the coverage probability is
\begin{equation}\label{eq:pc_uniform}
\begin{aligned}
P_c^{(\mathrm{un})}(\beta)
&=\int_0^\infty
\Bigg[
\sum_{n=0}^{m-1}
\frac{(-m\beta d_0^\alpha)^n}{n!}
\\
&\qquad\times
\left(
\frac{\mathrm{d}^n}{\mathrm{d}s^n}
G(s)^{N-1}
\right)_{s=m\beta d_0^\alpha}
\Bigg]
f_d^{(k)}(d_0)\,\mathrm{d}d_0,
\end{aligned}
\end{equation}
where
\begin{equation}\label{eq:G_uniform}
G(s)=\int_0^\infty
\left(1+\frac{s}{m}x^{-\alpha}\right)^{-m}
f_d^{(k)}(x)\,\dif x,
\end{equation}
and $f_d^{(k)}$ is the mixture density~\eqref{eq:mixture}.
\end{theorem}

\begin{IEEEproof}
Under uniform-Tx selection, the serving UAV is statistically
indistinguishable from an interferer, so
$f_{d_0}^{(k)}=f_d^{(k)}$. Since the $N-1$ interfering
distances are i.i.d. and independent of the fading gains,
the conditional Laplace transform of $I$ in~\eqref{eq:sir}
factorizes as
\begin{align}\label{eq:laplace_uniform}
\mathcal{L}_I(s)
&=\mathbb{E}\!\left[
\textstyle\prod_{i=1}^{N-1}e^{-sg_i d_i^{-\alpha}}
\right]\notag\\
&=\left(\int_0^\infty
\mathbb{E}_g[e^{-sgx^{-\alpha}}]
f_d^{(k)}(x)\,\mathrm{d}x\right)^{N-1}\notag\\
&=\left(\int_0^\infty
\left(1+\frac{s}{m}x^{-\alpha}\right)^{-m}
f_d^{(k)}(x)\,\mathrm{d}x\right)^{N-1}\notag\\
&=G(s)^{N-1},
\end{align}
where we used
$\mathbb{E}[e^{-tg}]=(1+t/m)^{-m}$ for
$g\sim\mathrm{Gamma}(m,1/m)$. Substituting
into~\eqref{eq:pc_cond} and averaging over $d_0$
gives~\eqref{eq:pc_uniform}.
\end{IEEEproof}

Differentiating~\eqref{eq:G_uniform} $n$ times under
the integral sign yields
\begin{equation}\label{eq:G_deriv}
\begin{split}
G^{(n)}(s)
={}&(-1)^n(m)_n\\
&\times\int_0^\infty
\frac{(x^{-\alpha}/m)^n}
{\left(1+\frac{s}{m}x^{-\alpha}\right)^{m+n}}
f_d^{(k)}(x)\,\dif x.
\end{split}
\end{equation}
The derivatives of the composite function $G(s)^{N-1}$
follow from the Taylor coefficients
$\{c_n=G^{(n)}(s)/n!\}$ via the power-series recursion
\begin{equation}\label{eq:recursion}
\begin{aligned}
p_0 &= c_0^{N-1},\\
p_n &= \frac{1}{nc_0}
\sum_{j=1}^n
\left[(N-1)j-(n-j)\right]c_jp_{n-j},
\end{aligned}
\end{equation}
so that
$\frac{\dif^n}{\dif s^n}G(s)^{N-1}=n!\,p_n$.

\subsection{Closest-Tx Selection}

Since the UAV positions, altitudes, and positioning errors
are independently distributed, the resulting UAV--Rx
distances are i.i.d. with PDF $f_d^{(k)}(x)$. Under
closest-Tx selection, the serving distance is therefore
the minimum of $N$ independent link distances.

\begin{theorem}\label{thm:closest}
Under closest-Tx selection, the coverage probability is
\begin{equation}\label{eq:pc_closest}
P_c^{(\mathrm{cl})}(\beta)
=\int_0^\infty
\Psi_{d_0}(m\beta d_0^\alpha)\,
f_{d_0}^{(k)}(d_0)\,\dif d_0,
\end{equation}
where
\begin{align}
\Psi_{d_0}(s)
&=\sum_{n=0}^{m-1}
\frac{(-s)^n}{n!}
\frac{\dif^n}{\dif s^n}
\left(G_{d_0}(s)^{N-1}\right),
\label{eq:pc_closest_psi}\\
G_{d_0}(s)
&=\int_{d_0}^\infty
\left(1+\frac{s}{m}x^{-\alpha}\right)^{-m}
f_d^{(k,\mathrm{cl})}(x|d_0)\,\dif x,
\label{eq:pc_closest_G}
\end{align}
with $f_{d_0}^{(k)}(d_0)$ denoting the serving-distance
PDF and $f_d^{(k,\mathrm{cl})}(x|d_0)$ the conditional
interferer-distance PDF derived in the proof.
\end{theorem}

\begin{IEEEproof}
Under closest-Tx selection, the serving distance is the
minimum order statistic of $N$ i.i.d. link distances,
with PDF~\cite{Sharma2019}
\begin{equation}\label{eq:min_pdf}
f_{d_0}^{(k)}(d_0)
=
N\left[1-F_d^{(k)}(d_0)\right]^{N-1}
f_d^{(k)}(d_0),
\end{equation}
where $F_d^{(k)}(x)$ is the CDF corresponding to
$f_d^{(k)}(x)$. Conditioned on $d_0$, the remaining
$N-1$ interferer distances are i.i.d. samples from
$f_d^{(k)}$ truncated to $(d_0,\infty)$, with PDF
\begin{equation}\label{eq:min_pdf_cond}
f_d^{(k,\mathrm{cl})}(x|d_0)
=
\frac{f_d^{(k)}(x)}
{1-F_d^{(k)}(d_0)},
\qquad x>d_0.
\end{equation}

Conditioned on the serving distance $d_0$, the
interferer distances are i.i.d. with PDF
$f_d^{(k,\mathrm{cl})}(x|d_0)$. Hence, the Laplace
transform factorizes as in~\eqref{eq:laplace_uniform},
with $G(s)$ replaced by $G_{d_0}(s)$. The recursion
in~\eqref{eq:recursion} applies accordingly.
\end{IEEEproof}

\section{Case Study}\label{sec:num}

\subsection{Numerical Parameters}

We consider the representative convex quadrilateral adopted
in~\cite{Vavoulas2026}, whose vertices in the original
Cartesian coordinate system are
$\bm{P}_1=(-200,-100)$,
$\bm{P}_2=(-150,300)$,
$\bm{P}_3=(150,350)$, and
$\bm{P}_4=(200,30)$ (all coordinates in $\mathrm{m}$). The corresponding deployment ellipse has its center
at $\bm{C}=(-13.9,117.0)\,\mathrm{m}$ and semi-axes
$a=285.9\,\mathrm{m}$ and $b=226.2\,\mathrm{m}$, yielding an area of
approximately $203,000\,\mathrm{m}^2$ and an eccentricity
of $\mathrm{e}=0.612$.

Throughout the analysis, we use a reference frame centered at the ellipse center, with its axes aligned with the major and minor axes. For reproducibility, the corresponding rotation matrix, whose columns represent the major- and minor-axis directions, is given by
\begin{equation}
\bm R=
\begin{bmatrix}
-0.661604 & 0.749853\\
-0.749853 & -0.661604
\end{bmatrix}.
\end{equation}
The coordinates in the adopted reference frame are obtained
as
$\bm{P}_i^{\mathrm{loc}}=\bm R^T(\bm{P}_i-\bm C)$.
The resulting NFZ vertices, rounded to two decimal places,
are
$\bm{P}_1^{\mathrm{loc}}=(285.84,4.02)$,
$\bm{P}_2^{\mathrm{loc}}=(-47.18,-223.13)$,
$\bm{P}_3^{\mathrm{loc}}=(-283.15,-31.25)$, and
$\bm{P}_4^{\mathrm{loc}}=(-76.28,217.95)$ 
(all coordinates in $\mathrm{m}$).
Accordingly, the ellipse is centered at the origin in this
reference frame, and its perimeter is
$L\approx1614.3\,\mathrm{m}$.

Unless otherwise specified, the following baseline
parameters are adopted: path-loss exponent $\alpha=3$,
UAV altitude $h\sim\mathcal{U}[50,150]\,\mathrm{m}$ with a mean
$100\,\mathrm{m}$, positioning-jitter standard deviation
$\sigma=2\,\mathrm{m}$, and swarm size $N=5$. Moreover, all Monte Carlo results are based on $60,000$ independent trials for each parameter value.

\subsection{NFZ Violation Probability}

\begin{figure}[h]
\centering
\includegraphics[width=0.7\columnwidth]{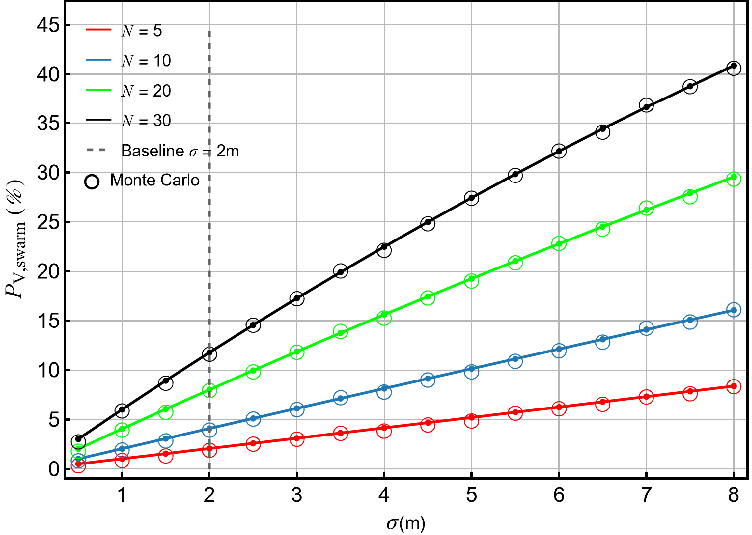}
\caption{Probability that at least one UAV violates the quadrilateral NFZ vs. the Gaussian jitter standard deviation.}
\label{fig:nfz_swarm}
\end{figure}

We next quantify the probability that at least one UAV violates the
ground-projected 2-D NFZ due to Gaussian positioning errors.
We consider isotropic horizontal Gaussian positioning errors with a
standard deviation $\sigma$ in each horizontal coordinate. Figure~\ref{fig:nfz_swarm} shows the swarm-level NFZ violation probability as a function of $\sigma$ for different swarm sizes. Over the considered range, the violation probability rises with both $\sigma$ and $N$. For the baseline value of $\sigma=2\,\mathrm{m}$, the corresponding probabilities are approximately $2.07\%$, $4.09\%$, $8.02\%$, and $11.78\%$ for $N=5$, $10$, $20$, and $30$, respectively. This trend indicates that positioning uncertainty has a greater impact on NFZ safety as the swarm size increases since a larger number of UAV increases the likelihood that at least one UAV enters the NFZ.

Figure~\ref{fig:nfz_swarm} highlights that the likelihood of an NFZ violation increases with the swarm size and can become significant for larger swarms. This is partly attributed to the baseline geometry, where the deployment ellipse passes through all four vertices of the NFZ, providing no clearance between the deployment contour and the protected region. To mitigate this risk, a positive geometric safety margin is introduced by expanding the deployment ellipse while keeping the NFZ unchanged. Specifically, the semi-axes are scaled according to $a_\kappa=a(1+\kappa/100)$ and $b_\kappa=b(1+\kappa/100)$, where $\kappa$ represents the relative expansion percentage, with $\kappa=0\%$ corresponding to the baseline configuration.

\begin{figure}[h]
\centering
\includegraphics[width=0.7\columnwidth]{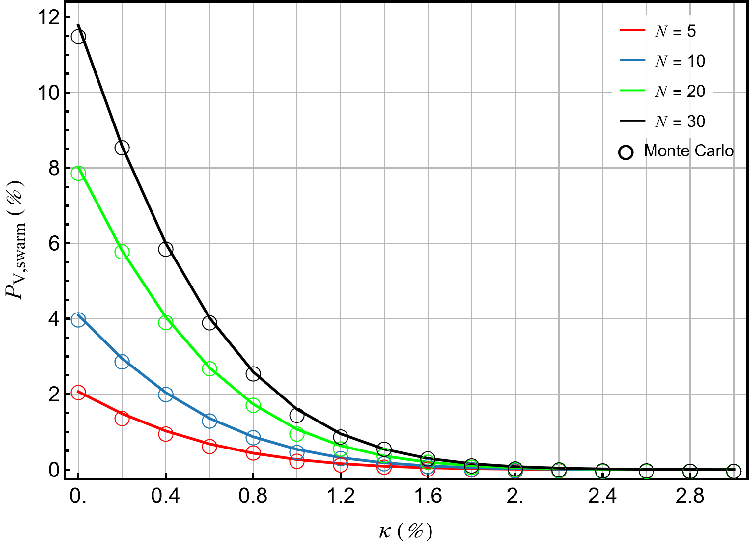}
\caption{Swarm-level NFZ violation probability vs. the relative geometric safety margin for \(\sigma=2\,\mathrm{m}\).}
\label{fig:nfz_kappa}
\end{figure}

Figure~\ref{fig:nfz_kappa} demonstrates the resulting swarm-level NFZ violation probability for $\sigma=2\,\mathrm{m}$, $\kappa\in[0,3]\%$, and $N\in\{5,10,20,30\}$. As expected, increasing the geometric safety margin leads to a substantial reduction in the violation probability. For instance, for $N=30$, the probability drops from $11.78\%$ at $\kappa=0\%$ to approximately $1.5\%$ at $\kappa=1\%$, becoming negligible for larger values of $\kappa$. The same decreasing trend is observed across all swarm sizes. However, for a given geometric safety margin, larger swarms still exhibit higher NFZ violation probabilities. Increasing the size of the deployment ellipse, even slightly, can further reduce the likelihood of NFZ violations.

\subsection{Coverage Probability}

\begin{figure}[h]
\centering
\includegraphics[width=0.7\columnwidth]{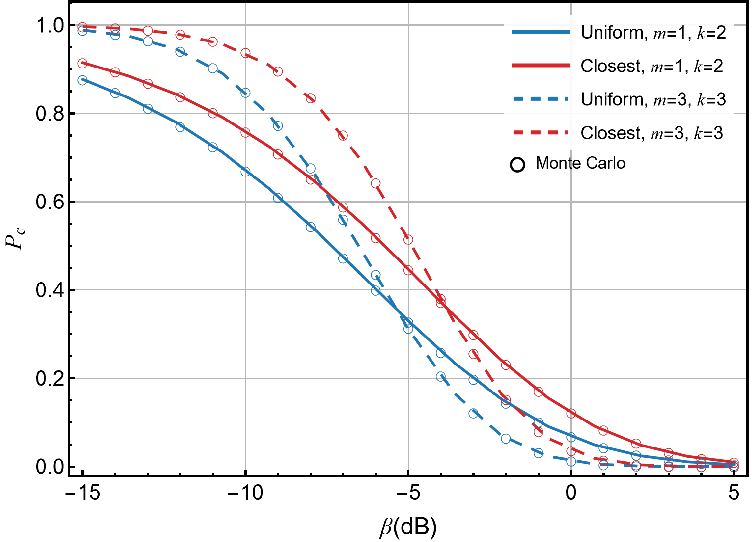}
\caption{Coverage probability vs. SIR threshold for $N=5$.}
\label{fig:covbeta}
\end{figure}

Figure~\ref{fig:covbeta} visualizes the coverage probability $P_c$ as a function of the SIR threshold $\beta$ for two representative configurations, namely $(m,k)=(1,2)$ and $(m,k)=(3,3)$. In both cases, the coverage probability decreases with higher SIR thresholds, while closest-Tx selection consistently outperforms uniform-Tx selection. For $(m,k)=(1,2)$, at $\beta=0\,\mathrm{dB}$, the coverage probability is approximately $0.08$ under uniform-Tx selection and $0.14$ under closest-Tx selection, corresponding to a relative improvement of about $75\%$. This improvement stems from selecting the shortest available link while excluding the serving UAV from the interference set. The $(m,k)=(3,3)$ configuration also exhibits higher coverage at low SIR thresholds. For instance, at $\beta=-10\,\mathrm{dB}$, the coverage probability is approximately $0.80$ and $0.95$ under the uniform-Tx and closest-Tx selection schemes, respectively. Nevertheless, since the two configurations differ in both the fading parameter and the dimensionality of the positioning jitter, their performance difference cannot be attributed to either factor individually.

\begin{figure}[h]
\centering
\includegraphics[width=0.7\columnwidth]{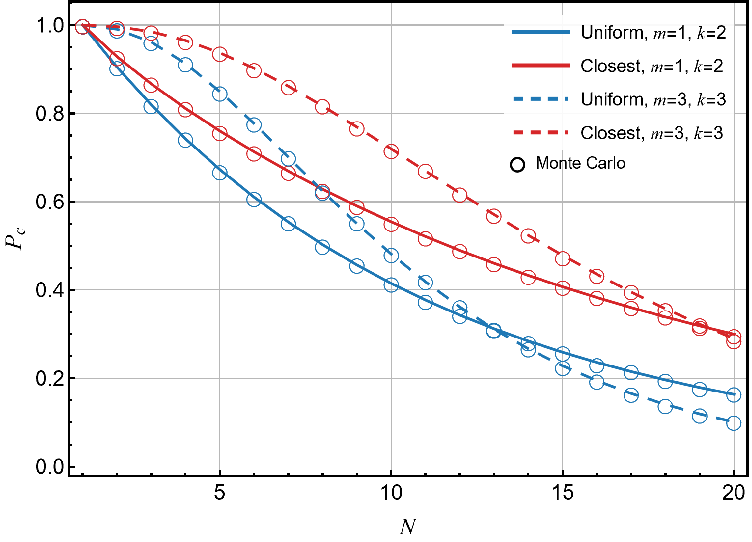}
\caption{Coverage probability vs. network size for $\beta=-10\,\mathrm{dB}$.}
\label{fig:vsN}
\end{figure}

Figure~\ref{fig:vsN} illustrates the coverage probability as a function of the swarm size $N$ for $\beta=-10\,\mathrm{dB}$. For $N=1$, both selection schemes yield unit coverage since no interfering UAVs are present and thermal noise is neglected. As the swarm size grows, the coverage probability decreases under both schemes due to the higher aggregate interference. This reduction is less significant under the closest-Tx selection scheme, as the serving distance becomes shorter with a larger swarm, partly compensating for the additional interference. For example, at $N=10$, the coverage probability for $(m,k)=(1,2)$ is approximately $0.41$ under uniform-Tx selection and $0.55$ under closest-Tx selection. For $(m,k)=(3,3)$, the corresponding values are approximately $0.47$ and $0.71$, respectively.

\begin{figure}[h]
\centering
\includegraphics[width=0.7\columnwidth]{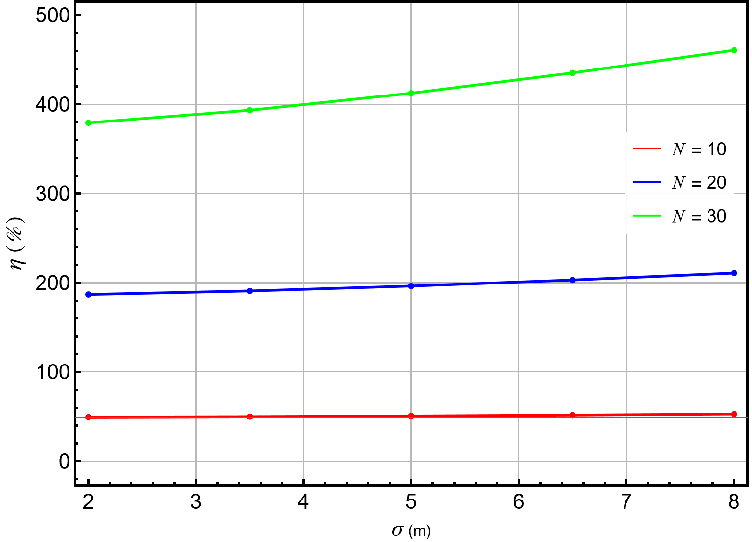}
\caption{Relative percentage improvement in coverage probability vs. jitter standard deviation at $\beta=-10\,\mathrm{dB}$ and $(m,k)=(3,3)$.}
\label{fig:gain}
\end{figure}

Finally, Fig.~\ref{fig:gain} depicts the relative coverage improvement achieved by closest-Tx selection over uniform-Tx selection, defined as
\begin{equation}
\eta=100\left(\frac{P_c^{(\mathrm{cl})}}{P_c^{(\mathrm{un})}}-1\right),
\label{eq:selection_improvement}
\end{equation}
where $P_c^{(\mathrm{cl})}$ and $P_c^{(\mathrm{un})}$ denote the corresponding coverage probabilities. The relative improvement grows with the positioning-jitter standard deviation for all considered swarm sizes. Furthermore, larger swarms yield higher values of $\eta$, indicating that the relative benefit of closest-Tx selection becomes more pronounced as positional uncertainty increases. It should be noted that this metric quantifies relative rather than absolute coverage improvement.

\section{Concluding Remarks}\label{sec:conc}

This paper developed a stochastic framework to analyze communication coverage and NFZ violation probability in finite UAV swarms deployed along an elliptical contour surrounding a convex quadrilateral NFZ. By accounting for random UAV altitudes and Gaussian positional jitter, we derived the corresponding link-distance distributions, coverage expressions under Nakagami-$\mathrm{m}$ fading for both uniform-Tx and closest-Tx selection schemes, as well as individual and swarm-level NFZ violation probabilities.

The results confirm that NFZ violations become more likely as positioning uncertainty and swarm size increase. They also demonstrate that even a modest geometric safety margin can significantly reduce this risk. Regarding coverage, closest-Tx selection consistently outperforms uniform-Tx selection, with its relative advantage becoming more pronounced at higher levels of positioning jitter and for larger swarms. Nevertheless, the coverage probability decreases as the swarm size grows, owing to the higher aggregate interference.

Future work will extend the proposed framework by considering imperfect antenna alignment, more realistic propagation conditions, non-uniform UAV deployments, and off-center Rx locations. Furthermore, heterogeneous UAV configurations will be investigated to provide further insight into the trade-off between communication coverage and NFZ protection.

\bibliographystyle{IEEEtran}
\bibliography{IEEEabrv,References}

\begin{thebibliography}{10}
\providecommand{\url}[1]{#1}
\csname url@samestyle\endcsname
\providecommand{\newblock}{\relax}
\providecommand{\bibinfo}[2]{#2}
\providecommand{\BIBentrySTDinterwordspacing}{\spaceskip=0pt\relax}
\providecommand{\BIBentryALTinterwordstretchfactor}{4}
\providecommand{\BIBentryALTinterwordspacing}{\spaceskip=\fontdimen2\font plus
\BIBentryALTinterwordstretchfactor\fontdimen3\font minus \fontdimen4\font\relax}
\providecommand{\BIBforeignlanguage}[2]{{%
\expandafter\ifx\csname l@#1\endcsname\relax
\typeout{** WARNING: IEEEtran.bst: No hyphenation pattern has been}%
\typeout{** loaded for the language `#1'. Using the pattern for}%
\typeout{** the default language instead.}%
\else
\language=\csname l@#1\endcsname
\fi
#2}}
\providecommand{\BIBdecl}{\relax}
\BIBdecl

\bibitem{Mozaffari2019}
M.~Mozaffari, W.~Saad, M.~Bennis, Y.-H. Nam, and M.~Debbah, ``A tutorial on {UAVs} for wireless networks: {Applications}, challenges, and open problems,'' \emph{{IEEE} Commun. Surveys Tuts.}, vol.~21, no.~3, pp. 2334--2360, 3rd Quart. 2019.

\bibitem{Geraci2022}
G.~Geraci, A.~Garcia-Rodriguez, M.~M. Azari, A.~Lozano, M.~Mezzavilla, S.~Chatzinotas, Y.~Chen, S.~Rangan, and M.~D. Renzo, ``What will the future of {UAV} cellular communications be? {A} flight from {5G} to {6G},'' \emph{{IEEE} Commun. Surveys Tuts.}, vol.~24, no.~3, pp. 1304--1335, 3rd Quart. 2022.

\bibitem{Gao2019NFZ}
Y.~Gao, H.~Tang, B.~Li, and X.~Yuan, ``Joint trajectory and power design for {UAV}-enabled secure communications with no-fly zone constraints,'' \emph{{IEEE} Access}, vol.~7, pp. 44\,459--44\,470, 2019.

\bibitem{Xu2020NFZ}
D.~Xu, Y.~Sun, D.~W.~K. Ng, and R.~Schober, ``Multiuser {MISO} {UAV} communications in uncertain environments with no-fly zones: Robust trajectory and resource allocation design,'' \emph{{IEEE} Trans. Commun.}, vol.~68, no.~5, pp. 3153--3172, May 2020.

\bibitem{Lee2024NFZ}
W.~Lee and K.~Lee, ``Robust trajectory and resource allocation for {UAV} communications in uncertain environments with no-fly zone: A deep learning approach,'' \emph{{IEEE} Trans. Intell. Transp. Syst.}, vol.~25, no.~10, pp. 14\,233--14\,244, Oct. 2024.

\bibitem{Heo2024NFZ}
K.~Heo, G.~Park, and K.~Lee, ``Joint optimization of {UAV} trajectory and communication resources with complete avoidance of no-fly-zones,'' \emph{{IEEE} Trans. Intell. Transp. Syst.}, vol.~25, no.~10, pp. 14\,259--14\,265, Oct. 2024.

\bibitem{Wu2024NFZ}
P.~Wu, X.~Yuan, Y.~Hu, and A.~Schmeink, ``Trajectory and user assignment design for {UAV} communication network with no-fly zone,'' \emph{{IEEE} Trans. Veh. Technol.}, vol.~73, no.~10, pp. 15\,820--15\,825, Oct. 2024.

\bibitem{Vavoulas2026}
A.~Vavoulas, N.~Vaiopoulos, K.~K. Delibasis, and H.~G. Sandalidis, ``Optimizing coverage in convex quadrilateral regions with a single {UAV},'' \emph{{IEEE} Trans. Veh. Technol.}, vol.~75, no.~11, pp. 26\,980--26\,993, Nov. 2026.

\bibitem{Azari2019}
M.~M. Azari, F.~Rosas, and S.~Pollin, ``Cellular connectivity for {UAVs}: Network modeling, performance analysis, and design guidelines,'' \emph{{IEEE} Trans. Wireless Commun.}, vol.~18, no.~7, pp. 3366--3381, Jul. 2019.

\bibitem{You2020}
J.~You, S.~Jung, J.~Seo, and J.~Kang, ``Energy-efficient {3-D} placement of an unmanned aerial vehicle base station with antenna tilting,'' \emph{{IEEE} Commun. Lett.}, vol.~24, no.~6, pp. 1323--1327, Jun. 2020.

\bibitem{Vavoulas2026TVT}
A.~Vavoulas, N.~Vaiopoulos, H.~G. Sandalidis, and K.~K. Delibasis, ``On the terminal location uncertainty in elliptical footprints: Application in air-to-ground links,'' \emph{{IEEE} Trans. Veh. Technol.}, vol.~75, no.~2, pp. 2881--2894, Feb. 2026.

\bibitem{Zhou2018Urban}
L.~Zhou, Z.~Yang, S.~Zhou, and W.~Zhang, ``Coverage probability analysis of {UAV} cellular networks in urban environments,'' in \emph{Proc. IEEE Int. Conf. Commun. Workshops (ICC Wkshps)}, Kansas City, MO, USA, May 2018.

\bibitem{Alzenad2019}
M.~Alzenad and H.~Yanikomeroglu, ``Coverage and rate analysis for vertical heterogeneous networks ({VHetNets}),'' \emph{{IEEE} Trans. Wireless Commun.}, vol.~18, no.~12, pp. 5643--5657, Dec. 2019.

\bibitem{Azari2017}
M.~M. Azari, Y.~Murillo, O.~Amin, F.~Rosas, M.-S. Alouini, and S.~Pollin, ``Coverage maximization for a {Poisson} field of drone cells,'' in \emph{Proc. IEEE 28th Annu. Int. Symp. Pers., Indoor, Mobile Radio Commun. (PIMRC)}, Montreal, QC, Canada, Oct. 2017.

\bibitem{Galkin2017}
B.~Galkin, J.~Kibi{\l}da, and L.~A. DaSilva, ``Coverage analysis for low-altitude {UAV} networks in urban environments,'' in \emph{Proc. IEEE Global Commun. Conf. (GLOBECOM)}, Singapore, Dec. 2017.

\bibitem{Cui2021}
Z.~Cui, K.~Guan, {\.I}.~G{\"u}ven{\c{c}}, C.~Oestges, and Z.~Zhong, ``Coverage analysis of cellular-connected {UAV} communications with {3GPP} antenna and channel models,'' in \emph{Proc. IEEE Global Commun. Conf. (GLOBECOM)}, Madrid, Spain, Dec. 2021.

\bibitem{Chetlur2017}
V.~V. Chetlur and H.~S. Dhillon, ``Downlink coverage analysis for a finite {3-D} wireless network of unmanned aerial vehicles,'' \emph{{IEEE} Trans. Commun.}, vol.~65, no.~10, pp. 4543--4558, Oct. 2017.

\bibitem{Sharma2019}
P.~K. Sharma and D.~I. Kim, ``Random {3D} mobile {UAV} networks: Mobility modeling and coverage probability,'' \emph{{IEEE} Trans. Wireless Commun.}, vol.~18, no.~5, pp. 2527--2538, May 2019.

\bibitem{Guo2022}
X.~Guo, C.~Zhang, F.~Yu, and H.~Chen, ``Coverage analysis for {UAV}-assisted mmwave cellular networks using {Poisson} hole process,'' \emph{IEEE Trans. Veh. Technol.}, vol.~71, no.~3, pp. 3171--3186, Mar. 2022.

\bibitem{Matracia2021}
M.~Matracia, M.~A. Kishk, and M.-S. Alouini, ``Coverage analysis for {UAV}-assisted cellular networks in rural areas,'' \emph{IEEE Open J. Veh. Technol.}, vol.~2, pp. 194--225, 2021.

\bibitem{Lohan2021}
P.~Lohan, D.~Mishra, and N.~Gupta, ``Optimal coverage-aware hovering {UAV} height,'' in \emph{Proc. IEEE Int. Conf. Adv. Netw. Telecommun. Syst. (ANTS)}, Hyderabad, India, Dec. 2021.

\bibitem{Zhou2018Uplink}
X.~Zhou, J.~Guo, S.~Durrani, and H.~Yanikomeroglu, ``Uplink coverage performance of an underlay drone cell for temporary events,'' in \emph{Proc. IEEE ICC Workshops (ICC Wkshps)}, Kansas City, MO, USA, May 2018.

\bibitem{Lou2025}
Z.~Lou, B.~E.~Y. Belmekki, and M.-S. Alouini, ``Coverage analysis of large-scale {HAPS} networks using directional beams,'' \emph{{IEEE} Trans. Aerosp. Electron. Syst.}, vol.~61, no.~4, pp. 9260--9275, Aug. 2025.

\bibitem{Jiang2024}
Y.~Jiang, F.~Meng, X.~Li, X.~Li, G.~Zhu, K.~Han, and Q.~Shi, ``Coverage analysis for air-ground integrated-sensing-and-communication networks,'' in \emph{Proc. Int. Conf. Ubiquitous Commun. (Ucom)}, Xi'an, China, Jul. 2024.

\bibitem{Olver2010}
F.~W.~J. Olver, D.~W. Lozier, R.~F. Boisvert, and C.~W. Clark, \emph{{NIST} Handbook of Mathematical Functions}.\hskip 1em plus 0.5em minus 0.4em\relax New York, NY, USA: Cambridge Univ. Press, 2010.

\bibitem{Gruber2011}
P.~M. Gruber, ``John and {Loewner} ellipsoids,'' \emph{Discrete Comput. Geom.}, vol.~46, no.~4, pp. 776--788, 2011.

\bibitem{Horwitz2024}
A.~Horwitz, \emph{Ellipses Inscribed in, and Circumscribed about, Quadrilaterals}.\hskip 1em plus 0.5em minus 0.4em\relax Boca Raton, FL, USA: CRC Press, 2024.

\bibitem{Bronshtein2015}
I.~N. Bronshtein, K.~A. Semendyayev, G.~Musiol, and H.~M{\"u}hlig, \emph{Handbook of Mathematics}, 6th~ed.\hskip 1em plus 0.5em minus 0.4em\relax New York, NY, USA: Springer-Verlag, 2015.

\bibitem{Andrews2011}
J.~G. Andrews, F.~Baccelli, and R.~K. Ganti, ``A tractable approach to coverage and rate in cellular networks,'' \emph{{IEEE} Trans. Commun.}, vol.~59, no.~11, pp. 3122--3134, Nov. 2011.

\bibitem{Haenggi2012}
M.~Haenggi, \emph{Stochastic Geometry for Wireless Networks}.\hskip 1em plus 0.5em minus 0.4em\relax New York, NY, USA: Cambridge Univ. Press, 2012.

\end{thebibliography}

\end{document}